\pdfoutput=1
\documentclass[letterpaper,twocolumn,10pt]{article}
\usepackage{arxiv_preprint}
\usepackage{booktabs,graphicx,subcaption,placeins,stfloats,xspace,enumitem}
\usepackage{algorithm}
\usepackage{multirow}
\usepackage[noend]{algpseudocode}

\setlist[itemize]{leftmargin=1.1em,topsep=1.5pt,partopsep=0pt}
\newcommand{\papertitle}{ChronoServe}

\newcommand{\systemname}{ChronoServe\xspace}

\title{\papertitle: High-Throughput Serving for Block-Diffusion Large Language Models}
\shorttitle{\papertitle: High-Throughput Serving for Block-Diffusion LLMs}

\author{%
  {\large
    Yifan Sui$^{1}$\hspace{1.4em}%
    Hao Wang$^{2}$\hspace{1.4em}%
    Ziyuan Wang$^{3}$\hspace{1.4em}%
    Kaiqiang Xu$^{4}$\hspace{1.4em}%
    Jianxun Li$^{1}$\hspace{1.4em}%
    Kai Chen$^{4}$%
  }\\[0.65em]
  $^{1}$Shanghai Jiao Tong University\hspace{1.8em}%
  $^{2}$Stevens Institute of Technology\\[0.2em]
  $^{3}$Tsinghua University\hspace{1.8em}%
  $^{4}$The Hong Kong University of Science and Technology%
}
\date{}

\hypersetup{
  pdfauthor={Yifan Sui, Hao Wang, Ziyuan Wang, Kaiqiang Xu, Jianxun Li, Kai Chen},
  pdftitle={ChronoServe: High-Throughput Serving for Block-Diffusion Large Language Models},
  pdfsubject={arXiv preprint},
  pdfkeywords={block-diffusion language models, LLM serving, continuous batching, GPU scheduling}
}

\begin{document}
\maketitle

\begin{abstract}
Block-diffusion large language models (dLLMs) generate text in fixed-size blocks whose denoising steps vary dynamically with token predictability.
Because requests cross block boundaries far more often than they arrive or complete, serving engines that couple block transitions to an autoregressive per-step host scheduler face a dilemma.
Isolating prompt rounds or locking batches to the slowest block wastes GPU compute.
Rescheduling after every step instead stalls the GPU behind unhideable CPU scheduling round-trips.

We present \systemname, a serving system that moves block transitions out of batch scheduling so the host scheduler intervenes only when requests arrive or complete.
Between scheduling passes, the GPU executes multi-step intervals using three mechanisms.
It co-batches prompt and denoising blocks in a uniform CUDA graph, runs in-place GPU block transitions over pre-leased KV pages, and keeps unfinished intra-block state in a GPU state table.
Evaluated across six open block-diffusion models, \systemname achieves 2.23$\times$ higher multi-GPU peak throughput on average than LMDeploy and vLLM.
Under online traffic, it expands serving capacity by up to 3.6$\times$ with sharply lower latency and exact decoding semantics.

\end{abstract}

\section{Introduction}
\label{sec:intro}

Diffusion large language models (dLLMs)~\cite{llada,dream,mercury} generate text by iteratively refining a span of tokens in parallel rather than emitting one token per step.
Predictable text spans converge in only a few steps, while harder spans require more~\cite{fastdllm,fastdllmv2}.
Because each forward pass can resolve many tokens at once, block-diffusion models often require far fewer steps per generated token than autoregressive (AR) models of comparable scale.
This efficiency has moved block-diffusion models into practical serving deployments.
Examples include commercial low-latency services such as Mercury~\cite{mercury} and open models such as LLaDA2~\cite{llada2}, SDAR~\cite{sdar}, and DiffusionGemma~\cite{diffusiongemma} scaling up to 100B parameters.

Serving block-diffusion models at high throughput exposes a structural mismatch with schedulers built for AR decoding.
Under Orca-style iteration-level continuous batching~\cite{orca}, the scheduler inspects the batch after every forward step.
That loop matches AR decoding because every step deterministically appends one token to each active request.
Step boundaries therefore coincide with request arrivals and completions.

\begin{figure}[!htbp]
  \centering
  \includegraphics[width=1.0\columnwidth]{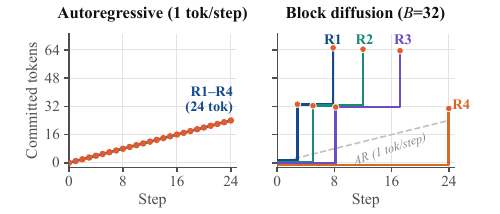}
  \caption{Committed tokens per step for requests R1--R4 ($B=32$). Unlike autoregressive (AR) decoding (left), block-diffusion requests finish their first blocks asynchronously at steps 3, 5, 8, and 24 (right; orange dots mark block transitions).}
  \label{fig:workload}
\end{figure}

In block-diffusion models, execution unfolds across a different hierarchy: requests consist of blocks, and blocks consist of steps (Figure~\ref{fig:workload}).
Each prompt block of $B$ known tokens completes in one step, while each denoising block iterates over $B$ masked positions for a variable number of steps until it converges.
Which rows finish their block on a given step depends on the tokens computed in that step.
Moreover, because a request traverses many prompt and denoising blocks over its lifetime, block transitions happen an order of magnitude more frequently than request arrivals and completions.

Existing serving systems retain the AR per-step scheduling loop and keep block transitions inside the batch scheduler.
This single-loop design traps them between two costly policies.
\emph{Coarse-grained synchronization} avoids frequent scheduling at the price of idle compute.
Isolating prompt processing into separate prefill rounds (e.g., SGLang~\cite{sglang}, vLLM~\cite{vllm}, and LMDeploy~\cite{lmdeploy}) interrupts ongoing generation and leaves batches underfilled or stalls queued prompts.
Locking the batch until the slowest denoising block converges instead forces finished rows to recompute converged blocks.
This redundant work wastes up to 58\% of batch row-steps.

\emph{Per-step rescheduling} takes the opposite extreme.
Even if a host scheduler avoids separate prompt rounds by mixing single-step prompt blocks with denoising blocks, several rows cross block boundaries on nearly every step.
Because the scheduler cannot tell which rows transitioned until the current GPU step finishes, it cannot prepare KV allocation or attention metadata ahead of time.
The GPU therefore stalls behind a full CPU scheduling pass on every step, and multi-GPU deployments add cross-GPU control coordination.
Together, these scheduling round-trips consume up to half of total step time.

Our key insight is that a block transition changes only which $B$-token block one request computes next, and does not change which requests belong to the batch.
\systemname applies this insight to extend Orca's principle to block-diffusion serving.
The batch scheduler still adjusts the batch whenever requests arrive or complete, while block transitions move out of the scheduler and run directly inside the GPU execution engine.
Between two scheduling passes, the GPU executes a multi-step \emph{execution interval} governed by one simple rule: every batch row continuously computes one block of some request.

Three system components follow directly from this rule.
First, because a prompt block simply finishes in one step, \systemname \emph{co-batches prompt and denoising blocks} inside one uniform CUDA graph.
Arriving prompts enter active rows directly without interrupting ongoing generation.
Second, when any row finishes a block during an interval, \systemname performs an \emph{in-place block transition} on the GPU.
It commits the finished block, claims a pre-leased KV page, and loads the next block without notifying the scheduler.
Third, updating batch membership at the end of an interval interrupts slower requests partway through a denoising block.
\systemname therefore stores unfinished intra-block state in a request-indexed \emph{GPU state table} so surviving blocks resume cleanly in the next interval.

We implement \systemname on SGLang~\cite{sglang} and FlashInfer~\cite{flashinfer}, and evaluate it across six open dense and Mixture-of-Experts (MoE) block-diffusion models spanning diverse block sizes and decoding rules.
In multi-GPU deployments, \systemname achieves 2.23$\times$ higher peak throughput on average than LMDeploy and vLLM.
Under online conversational traffic, it expands serving capacity by up to 3.6$\times$ and cuts mean time to first token by up to 95\% with exact decoding semantics.

This paper makes three contributions:
\begin{itemize}\setlength{\itemsep}{0.5pt}\setlength{\parskip}{0pt}
  \item We characterize block-transition dynamics and per-step scheduling dependencies across six open block-diffusion models, showing why coupled scheduling causes compute waste or unhideable scheduling round-trips (\S\ref{sec:motivation}).
  \item We design \systemname to take block transitions out of batch scheduling via prompt-denoising co-batching, GPU in-place block transitions, and cross-interval state management (\S\ref{sec:overview}--\S\ref{sec:design}).
  \item We implement and evaluate \systemname across four decoding rules, demonstrating substantial throughput and latency gains over mainstream serving engines (\S\ref{sec:impl}--\S\ref{sec:evaluation}).
\end{itemize}

\section{Background and Motivation}
\label{sec:motivation}

\subsection{Block-Diffusion Execution Model}
\label{sec:mot-block}

An autoregressive (AR) language model generates one token per request on each forward iteration.
Every iteration advances all active requests by the same fixed amount, so emitted token count directly reflects request progress and every iteration boundary matches a natural scheduling point.

In a block-diffusion model~\cite{blockdiffusion}, requests consist of blocks, and blocks consist of steps (Figure~\ref{fig:workload}).
Text is generated one fixed-size block of $B$ tokens at a time, where $B$ ranges from 4 to 256 across current models.
Each new \emph{denoising block} starts with all $B$ positions filled with undecided mask tokens.

Each forward pass, called a \emph{step}, processes all $B$ tokens of the active block together.
Within the active block, tokens attend bidirectionally to one another and causally to the KV cache of all prior blocks.
Each block's KV cache occupies one fixed-size $B$-token \emph{KV page}.
After each forward pass, a confidence or editing rule updates a subset of the block's tokens and refreshes the active KV page in place.
A denoising block converges once a step leaves all $B$ tokens unchanged or reaches the block's step limit.
Its finalized tokens and KV page then freeze as committed history, and the request transitions to its next block.

Most block-diffusion models process input prompts using the exact same block layout and attention pattern (separate-encoder models such as DiffusionGemma~\cite{diffusiongemma} instead encode prompts causally before entering the same $B$-token denoising loop).
An incoming prompt is split into contiguous $B$-token \emph{prompt blocks}, and each prompt block fills its KV page in a single step.
Any trailing partial prompt block forms the fixed prefix of the request's first denoising block.
Every active request in a batch of $bs$ requests therefore occupies one physical \emph{batch row} of $B$ tokens per step, whether processing a prompt block or denoising output tokens.
Together, these rows form a uniform $[bs, B]$ input tensor.

This block-level execution model changes two fundamental properties of serving.
First, a step no longer equals a fixed unit of output progress.
One denoising step may resolve one token or twenty, and a block may converge in two steps or thirty.
Second, while a denoising block is still running, the row holds uncommitted intra-block state that committed tokens cannot capture.
This state includes partially resolved tokens, mask positions, per-block counters, and algorithm-specific tensors.

\subsection{Block-Diffusion Workload Characteristics}
\label{sec:mot-skew}

Because block convergence depends on local token predictability, the number of steps per block varies widely across requests and across blocks within the same response.
Even tiny prompt differences desynchronize a batch.
When serving eight copies of a 32-token prompt on LLaDA2.1-mini, changing just one prompt token per request widens the median step gap between the fastest and slowest converging blocks in a batch from 4 to 18 steps.
Across six open block-diffusion models profiled on ShareGPT,\footnote{Unless noted otherwise, measurements in \S\ref{sec:motivation} profile our six evaluated models (\S\ref{sec:eval-setup}) on ShareGPT under four-GPU tensor parallelism with maximum batch size $N_{\max}=64$.} the 90th-percentile block requires 2.1$\times$ to 14$\times$ as many steps as the 10th-percentile block.
Adaptive acceleration rules~\cite{fastdllm,fastdllmv2,dkvcache,dllmcache,dinfer} widen this gap further by letting predictable blocks finish earlier.
Roughly half of this variance occurs across consecutive blocks of the \emph{same} request, so admission-time bucketing by prompt length or request speed cannot eliminate it.

Because each request traverses multiple prompt blocks and multiple denoising blocks, block transitions occur far more often than request arrivals and completions.
Across the $B \in \{4, 32\}$ models in our study, block transitions occur 7$\times$ to over 50$\times$ more often than request arrivals and completions, split roughly evenly between prompt and denoising blocks.
Under a saturated 64-row mixed batch on these models, an average of 5 to 34 rows undergo a block transition on every step, and which rows transition is known only after the GPU completes that step.
Only wide-block models such as DiffusionGemma ($B=256$), where most conversational responses fit inside a single denoising block, see roughly one denoising transition per request.

\subsection{Scheduling Bottlenecks in Existing Systems}
\label{sec:mot-costs}

\begin{figure}[!htbp]
  \centering
  \includegraphics[width=1.0\columnwidth]{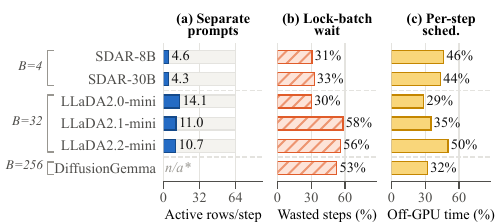}
  \caption{Costs of coupled scheduling policies measured on a shared operator backend over ShareGPT ($N_{\max}=64$). $^*$DiffusionGemma uses a separate causal prompt encoder.}
  \label{fig:baseline-costs}
\end{figure}

Existing engines keep the AR per-step scheduling loop and tie block transitions to the batch scheduler.
This coupling forces serving systems to choose among three policies: \emph{separate prompt rounds}, \emph{lock-batch waiting}, and \emph{per-step rescheduling}.
To isolate scheduling policy from kernel differences, Figure~\ref{fig:baseline-costs} measures all three on the same SGLang operator backend over ShareGPT ($N_{\max}=64$).

\begin{figure}[!htbp]
  \centering
  \includegraphics[width=1.0\columnwidth]{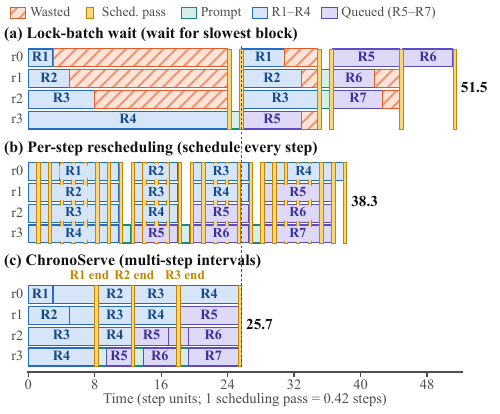}
  \caption{Illustrative timelines for R1--R4 and queued R5--R7 (time in step units; 1 scheduling pass = 0.42 steps from Figure~\ref{fig:baseline-costs}c). White gaps beside green blocks mark prompt-round stalls.}
  \label{fig:schedules}
\end{figure}

To trace these policies on a concrete execution, we use a running example throughout the paper: at $t=0$, requests R1--R4 are running with first denoising blocks requiring 3, 5, 8, and 24 steps (Figure~\ref{fig:workload}), while R5 waits in the queue with one prompt block followed by denoising blocks alongside queued R6--R7.
We write $\text{R}i_j$ for request $\text{R}i$'s $j$-th denoising block (e.g., $\text{R2}_2$) and $\text{R}i_{pk}$ for its $k$-th prompt block (e.g., $\text{R5}_{p1}$).
Figure~\ref{fig:schedules} illustrates the resulting timelines, setting one scheduling pass to 0.42 steps based on the measured off-GPU share on SDAR-8B.

\paragraph{Separate prompt rounds underfill the batch.}
\label{sec:mot-phase}
In AR serving, engines separate prefill from decode because their query shapes differ drastically: prefill processes hundreds of prompt tokens per request, while decode processes one.
Mixing them requires ragged batches~\cite{sarathi} that break fixed-shape decode CUDA graphs.
In block diffusion, that shape mismatch disappears because both prompt blocks and denoising blocks share the same $[1, B]$ row shape.
Yet existing engines adapted from AR serving (e.g., SGLang, vLLM, and LMDeploy) still separate prompt prefill from denoising into distinct phases.

Under saturated ShareGPT load, separate prompt rounds account for over 94\% of all forward steps and average fewer than two requests per step.
They collapse mean batch occupancy below a quarter of the 64-row capacity (Figure~\ref{fig:baseline-costs}a).
Reading model weights from GPU memory dominates step time even for a two-row batch, so sparse prompt rounds take nearly as long as full 64-row steps.
They also stall ongoing denoising requests, as seen on R2--R4 during R5's prompt step in Figure~\ref{fig:schedules}b.
Batching queued prompts into eager prefill rounds (as in LMDeploy) improves occupancy, yet phase switches still stall generation and raise queueing delay.

\paragraph{Lock-batch waiting wastes GPU compute.}
\label{sec:mot-idle}
Across asynchronous denoising boundaries, freezing the entire batch until the slowest block converges avoids frequent scheduling (Figure~\ref{fig:schedules}a).
Rows that finish early repeatedly recompute their converged blocks and discard the results, wasting up to 58\% of GPU row-steps (Figure~\ref{fig:baseline-costs}b).
Faster adaptive decoders amplify this penalty: LLaDA2.1-mini halves median steps per block relative to LLaDA2.0-mini, yet its wider step spread nearly doubles wasted row-steps from 30\% to 58\%.

\paragraph{Per-step rescheduling stalls behind host round-trips.}
\label{sec:mot-rebuild}
Alternatively, invoking the batch scheduler after every step commits finished blocks immediately and updates the batch (Figure~\ref{fig:schedules}b).
Even when a host scheduler co-batches prompt and denoising blocks to avoid phase switches, multiple rows still transition on almost every step.
Each scheduling pass synchronizes with the GPU to check convergence, allocates KV pages, replans paged attention, and coordinates across GPUs under tensor parallelism.
The time of one step is therefore:
\begin{equation}
  T_{\text{step}} = T_{\text{fwd}} + T_{\text{sched}}.
  \label{eq:step-time}
\end{equation}

In AR serving, every row deterministically adds one token per step.
Asynchronous AR schedulers (such as vLLM~V1 and SGLang overlap scheduling) can therefore prepare next-step KV metadata in advance and hide $T_{\text{sched}}$ behind $T_{\text{fwd}}$.
In block diffusion, which rows need new KV pages and new input blocks is known only after $T_{\text{fwd}}$ finishes.
The scheduling pass therefore sits on the critical path of every step, consuming 29\% to 50\% of step time outside GPU execution (Figure~\ref{fig:baseline-costs}c).
Equation~\eqref{eq:step-time} also implies a direct scaling trend: as GPUs get faster or tensor parallelism shortens $T_{\text{fwd}}$, the fixed scheduling pass $T_{\text{sched}}$ takes up a larger share of step time.

\paragraph{Unfinished block state across batch updates.}
\label{sec:mot-stranded}
Amortizing $T_{\text{sched}}$ requires running multiple GPU steps between scheduling passes.
Whenever a scheduling pass updates batch membership to remove completed requests or admit queued arrivals, slower requests are interrupted partway through a denoising block.
In Figure~\ref{fig:schedules}c, for instance, R4 is interrupted mid-block at steps 8, 12, and 17.
In AR serving, emitted token IDs fully capture a request's progress, so surviving requests can move across batch rows freely.
In block diffusion, an interrupted row holds uncommitted intra-block state that committed tokens cannot reconstruct.
Discarding that state forces interrupted blocks to restart from scratch and wastes most GPU steps.
Copying per-row state tensors through host memory on every scheduling pass instead adds latency that grows linearly with batch size.

\section{\systemname Overview}
\label{sec:overview}

\begin{figure}[!htbp]
  \centering
  \includegraphics[width=1.0\columnwidth]{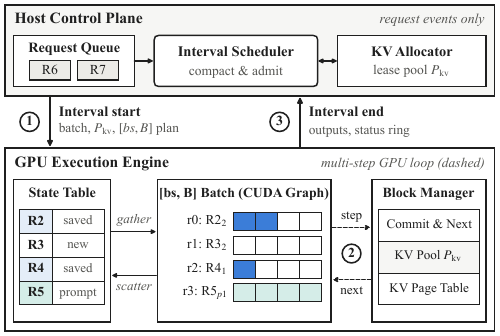}
  \caption{\systemname architecture at the step~8 scheduling pass of Figure~\ref{fig:schedules}c: interval start (\textcircled{1}), GPU multi-step execution (\textcircled{2}), and interval end (\textcircled{3}).}
  \label{fig:arch}
\end{figure}

\systemname separates request-level batch scheduling on the host CPU from step- and block-level execution on the GPU.
Instead of invoking the scheduler after every step, \systemname executes contiguous multi-step \emph{execution intervals} on the GPU.
Control returns to the host only when batch membership must change or a latency bound expires.
Figure~\ref{fig:arch} illustrates the system architecture and traces one interval on our running example.

\paragraph{Architecture.}
On the host control plane, the \emph{interval scheduler} manages the request queue and coordinates with the \emph{KV allocator}, which manages GPU KV cache memory in fixed-size $B$-token \emph{KV pages}~\cite{vllm}.
On the GPU execution engine, three components cooperate so every batch row stays busy across an entire interval.
First, a \emph{uniform $[bs, B]$ batch executor} runs prompt blocks and denoising blocks together inside a single captured CUDA graph (\S\ref{sec:cobatch}).
Second, an \emph{in-place block manager} commits converged blocks, claims pre-leased KV pages from a GPU pool, and updates KV page indices directly in GPU memory (\S\ref{sec:chain}).
Third, a \emph{request-indexed GPU state table} holds unfinished intra-block state in stable per-request slots so surviving requests move across physical batch rows without host copies or block restarts (\S\ref{sec:state}).

\paragraph{Lifecycle of an execution interval.}
Figure~\ref{fig:arch} traces the interval starting at step~8 of Figure~\ref{fig:schedules}c.
At this point, R1 has just finished its final denoising block while R5 waits in the queue with prompt block $\text{R5}_{p1}$ (and R6--R7 wait behind it).
Among the surviving requests, R2 and R4 are partway through blocks $\text{R2}_2$ and $\text{R4}_1$, while R3 is ready to begin $\text{R3}_2$.

At \textbf{interval start} (\textcircled{1}), the host scheduler compacts the surviving requests $\{\text{R2}, \text{R3}, \text{R4}\}$ into batch rows \texttt{r0--r2} and admits $\text{R5}_{p1}$ into \texttt{r3}.
A fused GPU \textsc{Gather} kernel restores each surviving request's unfinished block state ($\text{R2}_2$ and $\text{R4}_1$) from its persistent request slot into its newly assigned batch row.
Finally, the host leases a pool of free KV pages $P_{\text{kv}}$ to the GPU and builds the fixed $[bs, B]$ paged-attention query plan once for the interval.
Under light load ($bs < N_{\max}$), arriving multi-block prompts can also borrow spare rows to ingest multiple prompt blocks in parallel before entering the interval.

During \textbf{multi-step GPU execution} (\textcircled{2}), the host issues up to $Q$ asynchronous replays of the captured $[bs, B]$ CUDA graph and polls a small status ring in pinned host memory without blocking (\S\ref{sec:chain-exit}).
This lightweight host loop skips GPU synchronization, KV allocation, batch rebuilding, and attention replanning on every step.
Whenever a row finishes its current prompt or denoising block, the in-place block manager handles the transition directly on the GPU.
It commits the finalized block, claims a fresh KV page from $P_{\text{kv}}$, loads the next block into the same row, and refreshes its KV page pointers.
In our example, this GPU path handles both $\text{R5}_{p1}$ after step~9 and $\text{R2}_2$ four steps later without involving the host scheduler.

At \textbf{interval end} (\textcircled{3}), an exit condition fires through the status ring.
A fused GPU \textsc{Scatter} kernel saves unfinished block state from surviving rows back into their request slots and frees retired slots.
The engine copies finalized output blocks to the host in one packed transfer and returns all unused KV pages in $P_{\text{kv}}$ to the global KV allocator.
Because finalized tokens return to the host at interval end, interval length sets the streaming granularity, which our exit policy bounds (\S\ref{sec:chain-exit}).
Across our seven-request timeline in Figure~\ref{fig:schedules}c, \systemname completes all requests in 25.7 step units using only 4 scheduling passes.
Per-step rescheduling takes 38.3 units with 27 scheduling passes, and lock-batch waiting takes 51.5 units with 6 passes.

\section{\systemname Design}
\label{sec:design}

\systemname's design follows a single invariant: throughout an execution interval, every batch row continuously executes one $B$-token block.
Four mechanisms realize this invariant: prompt--denoising co-batching, GPU in-place block transitions, cross-interval state management, and interval control.

\subsection{Co-Batching Prompt and Denoising Blocks}
\label{sec:bounded}
\label{sec:cobatch}
\label{sec:idle-row}

Prompt blocks and denoising blocks share the same $B$-token width and block-causal attention pattern (\S\ref{sec:mot-block}).
They differ only in step count: a prompt block finishes in one step, while a denoising block iterates until convergence.
\systemname therefore treats prompt blocks as ordinary single-step blocks inside one fixed-shape $[bs, B]$ CUDA graph.
It adapts prompt ingestion across saturated load, light load, and long contexts while keeping the same $B$-token KV page layout.

\paragraph{Saturated load: mixing prompt and denoising rows.}
When the batch is full, arriving prompt blocks fill newly freed rows alongside ongoing denoising rows (such as $\text{R5}_{p1}$ alongside R2--R4 in Figure~\ref{fig:arch}).
Both execute inside the same $[bs, B]$ captured CUDA graph, so active generation never pauses behind separate prompt rounds.
Once admitted, a request steps through its prompt blocks and transitions directly into its first denoising block on the GPU without a host scheduling pass.

\paragraph{Light load: idle-row borrowing.}
When fewer than $N_{\max}$ requests are active ($bs < N_{\max}$), stepping through a prompt one block at a time leaves spare rows unused.
This makes TTFT grow linearly with prompt length.
For example, a 256-token prompt on a $B=4$ model spans 64 prompt blocks and would require 64 sequential steps before denoising starts.
Because all prompt tokens are known on arrival, consecutive prompt blocks have no output-token dependency on one another.

\begin{figure}[!htbp]
  \centering
  \includegraphics[width=1.0\columnwidth]{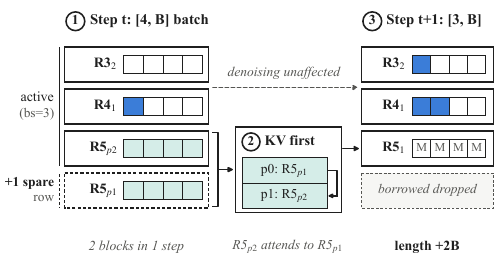}
  \caption{Idle-row borrowing ($N_{\max}=4$, $bs=3$): R5 borrows one spare row for $\text{R5}_{p1}$ (\textcircled{1}), writes both KV pages before attention (\textcircled{2}), and drops the borrowed row on step $t{+}1$ (\textcircled{3}).}
  \label{fig:cobatch}
\end{figure}

\systemname exploits spare rows through \emph{idle-row borrowing} (Figure~\ref{fig:cobatch}), which runs as one or more widened prelude steps before entering the fixed-$[bs, B]$ interval.
An arriving prompt with multiple full prompt blocks temporarily borrows $n$ spare rows subject to $bs + n \le N_{\max}$ (\textcircled{1}).
Using its assigned \emph{base row} plus $n$ borrowed rows, it processes $n+1$ prompt blocks in parallel by replaying the pre-captured $[bs+n, B]$ CUDA graph.
In the 256-token example above, borrowing 15 spare rows lets the prompt ingest 16 blocks per step and finish in 4 steps instead of 64.

Inside each widened step, \systemname places the $n$ earlier prompt blocks in the borrowed rows and the latest block in the base row.
In Figure~\ref{fig:cobatch}, $\text{R5}_{p1}$ occupies the borrowed row while $\text{R5}_{p2}$ occupies the base row.
Within every transformer layer, all $n+1$ blocks write their KV entries into the request's shared KV page table before self-attention (\textcircled{2}), even on models that normally write KV afterward.
Assigning each block its cumulative prefix length ensures that later prompt blocks attend to earlier ones within the exact same step.

When the widened step completes, \systemname drops the borrowed rows and advances the base row by $(n+1)B$ tokens (\textcircled{3}).
Placing the latest block in the base row lets the surviving row continue directly from the end of the ingested prefix without disturbing other active rows.
Widened steps repeat until at most one full prompt block remains.
That final block enters the standard $[bs, B]$ interval in the base row and transitions directly into denoising on the GPU.
Spare rows are granted in FCFS order and shrink to zero as $bs$ reaches $N_{\max}$.

\paragraph{Long contexts: block-aligned chunked prefill.}
On small-block models, prompts of 8K--31K tokens span 2,000--8,000 blocks.
Ingesting such prompts $B$ tokens per row requires many forward steps and amplifies model-weight reads from GPU memory.
For long prompts (e.g., $\ge 512$ tokens on $B=4$ models), \systemname runs a \emph{block-aligned, block-causal chunked prefill} pass that skips the output logits head (\S\ref{sec:impl}).
Because this pass writes directly into the same $B$-token KV page layout, the request enters standard $[bs, B]$ execution immediately afterward with its prefix cached.

\subsection{In-Place Block Transitions}
\label{sec:chain}
\label{sec:chain-gpu}
\label{sec:chain-attn}
\label{sec:distributed}

Once prompt blocks and denoising blocks share a full batch, many rows cross block boundaries on nearly every step (\S\ref{sec:mot-skew}).
In existing engines, each transition triggers a CPU scheduling pass to allocate a KV page, check stopping criteria, replan paged attention, and coordinate across GPUs.
\systemname moves the entire block transition path onto the GPU.

\paragraph{Pre-leased KV page pool and in-place page claiming.}
At interval start, the host stages compact per-row bounds once: prompt length $L$, remaining output token budget, stop-token IDs, and a flat buffer of uningested prompt tokens.
At the same time, the KV allocator leases a contiguous \emph{KV page pool} $P_{\text{kv}}$ of $M$ free $B$-token KV pages to the GPU.
\systemname sizes the pool adaptively as
\[
M = \min\bigl(\textit{avail},\; bs \cdot Q,\; \lceil 1.5 \hat{M} \rceil + bs\bigr).
\]
Here $bs \cdot Q$ upper-bounds transitions in an interval (at most one per row per step).
The term $\hat{M}$ tracks recent per-interval page consumption via a fast-rise, slow-decay exponential moving average (EMA).
The $1.5\times$ factor plus one page per row absorbs transition bursts while keeping transient in-flight pool usage small.
All unclaimed pages return to the global KV allocator at interval end.

\begin{figure}[!htbp]
  \centering
  \includegraphics[width=1.0\columnwidth]{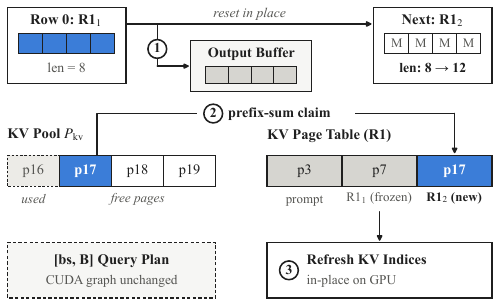}
  \caption{In-place GPU block transition when $\text{R1}_1$ converges ($B=4$): freeze page \texttt{p7} and append output (\textcircled{1}), claim free page \texttt{p17} via prefix sum (\textcircled{2}), and refresh KV page indices (\textcircled{3}).}
  \label{fig:chaining}
\end{figure}

At the end of every forward step, a GPU kernel inspects all $bs$ rows in parallel and classifies each row (\textcircled{1} in Figure~\ref{fig:chaining}).
A row is marked \emph{continue} if its denoising block has not converged, or \emph{retire} if it emits a stop token or hits its generation budget.
It is marked \emph{advance} if it finishes a prompt block or converges on a denoising block with remaining budget.
Retired rows stay in the fixed-shape batch with empty KV prefixes until interval end.
Because every step updates the active KV page in place, block convergence freezes that page as committed history and appends the $B$ finalized tokens to a GPU output buffer.

Next, all \emph{advance} rows claim fresh KV pages from $P_{\text{kv}}$ using a deterministic parallel prefix sum over row indices (\textcircled{2}).
Each advancing row writes its claimed page ID into its KV page table and increases its sequence length by $B$.
It then loads either its next $B$ prompt tokens (while sequence position $< L$) or fresh mask tokens and resets its per-block decoder counters.
If a transition burst exhausts $P_{\text{kv}}$ mid-interval, any remaining \emph{advance} rows pause with empty prefixes and signal interval end so the host refills the pool on the next interval.
Prompt-to-prompt, prompt-to-denoising, and denoising-to-denoising transitions all execute through this single GPU data path.

\paragraph{Fixed query-shape paged attention.}
Standard paged-attention engines such as FlashInfer~\cite{flashinfer} run a CPU planning routine whenever sequence lengths change.
In AR decoding, each row has only one query token, so the planner splits long KV histories across thread blocks (split-KV) to keep GPU multiprocessors busy.
Because those split boundaries depend on each row's KV length, every length change invalidates the attention plan and requires a host scheduling pass.

In block diffusion, every row naturally carries $B$ query tokens, giving $bs \times B$ parallel queries across the batch (256 to 16,384 queries at $N_{\max}=64$).
With split-KV disabled, thread-block partitioning depends solely on this fixed $[bs, B]$ query shape rather than per-row KV lengths.
Advancing a row changes only which KV pages that row reads, never its query shape.
\systemname therefore builds the $[bs, B]$ attention query plan once at interval start inside the captured CUDA graph.
After each step, an in-place GPU kernel refreshes only the KV page-index arrays and per-row prefix lengths directly in GPU memory (\textcircled{3} in Figure~\ref{fig:chaining}).
Retired and paused rows receive empty prefixes.
The full forward step, block transition, and KV-index refresh therefore stay locked inside a single GPU stream with zero CPU--GPU synchronization.

\paragraph{Zero-coordination tensor parallelism.}
Under tensor parallelism (TP), model weights are sharded across GPUs while every TP rank processes the exact same input tokens on every step.
Because row classification, pool sizing, and prefix-sum page claiming are deterministic, all TP ranks make identical block-transition decisions.
They update their local KV page tables in exact lockstep with \emph{zero inter-GPU coordination for block transitions}.
Only when spare rows exist ($bs < N_{\max}$) does rank~0 piggyback a single-word arrival flag onto the step's status update via a GPU max-all-reduce.
Every rank then ends the interval on the exact same step.

\subsection{Cross-Interval State Management}
\label{sec:state}
\label{sec:state-device}
\label{sec:state-generality}

\begin{figure}[!htbp]
  \centering
  \includegraphics[width=1.0\columnwidth]{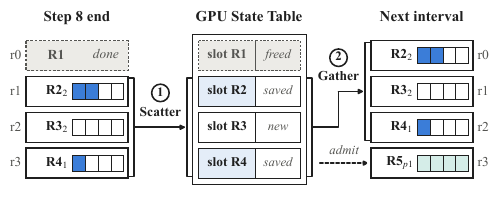}
  \caption{Request-indexed GPU state table across the step~8 interval boundary when R1 completes. \textsc{Scatter} saves surviving rows \texttt{r1--r3} into slots \texttt{R2--R4} and frees \texttt{slot~R1} (\textcircled{1}); \textsc{Gather} restores them into compacted rows \texttt{r0--r2} while $\text{R5}_{p1}$ enters \texttt{r3} (\textcircled{2}).}
  \label{fig:statetable}
\end{figure}

Ending an interval to remove finished requests or admit new arrivals interrupts slower requests partway through a denoising block.
In Figure~\ref{fig:statetable}, removing finished request R1 at step~8 shifts R2--R4 from rows \texttt{r1--r3} into compacted rows \texttt{r0--r2} while R2 and R4 are still mid-block.
An interrupted denoising block holds uncommitted intra-block state (partially resolved token IDs, mask bitmaps, per-block counters, and decoder-specific tensors) that committed output tokens cannot reconstruct.

\systemname decouples persistent logical \emph{request slots} from transient physical \emph{batch rows}.
Each admitted request owns one stable slot in a pre-allocated \emph{GPU state table} for its lifetime.
Physical batch rows instead belong to a request only for a single interval.
At interval end, a fused GPU \textsc{Scatter} kernel saves uncommitted state from surviving rows into their request slots and frees retired slots (\textcircled{1} in Figure~\ref{fig:statetable}).
Finalized output blocks then copy to the host in one packed buffer.
At the next interval start, the host compacts surviving requests and admits queued arrivals into dense batch rows.
A fused GPU \textsc{Gather} kernel restores surviving state into the new rows and initializes fresh state for new arrivals (\textcircled{2}).
Because both kernels parallelize across rows inside GPU memory, interval-boundary overhead stays flat below 0.7\,ms as batch size scales (\S\ref{sec:eval-ablation}).

Treating each request slot as opaque per-decoder state keeps the scheduler and transition kernels independent of specific diffusion update rules.
As detailed in \S\ref{sec:impl}, this interface uniformly supports confidence-threshold unmasking, iterative editing, dynamic insertion and deletion, and soft-embedding renoising.
Separate-encoder models such as DiffusionGemma run a captured causal-encode CUDA graph to populate prompt and committed-block KV pages.
They then reuse the same fixed query-shape paged attention and GPU state table across paired bidirectional-denoise CUDA graphs.

\subsection{Execution Interval Control}
\label{sec:chain-exit}

With block transitions and mid-block state handled on the GPU, the host scheduler decides only when to end an active interval and which requests to admit next.
Algorithm~\ref{alg:interval} summarizes the execution loop and exit checks.

\begin{algorithm}[!htbp]
\caption{Execution Interval Loop and Exit Control}
\label{alg:interval}
\small
\begin{algorithmic}[1]
\State \textbf{Interval start:} compact survivors, admit arrivals, \textsc{Gather} state, lease $P_{\text{kv}}$, build $[bs, B]$ query plan
\For{$k = 0$ \textbf{to} $Q - 1$}
  \State Replay captured $[bs, B]$ CUDA graph (forward + in-place block transitions + KV page index refresh)
  \State Enqueue status tuple $s_k$ into pinned ring[$k \bmod 4$]
  \If{$k \ge 2$}
    \State $s \gets \text{host\_read}(\text{ring}[(k - 2) \bmod 4])$ \Comment{2-step lag}
    \If{$s.\text{retired} \ge K$ \textbf{or} $s.\text{retired} = bs$ \textbf{or} $s.\text{pool\_empty}$}
      \State \textbf{break} \Comment{Cap empty-row ratio or refill pool}
    \EndIf
    \If{$bs < N_{\max}$ \textbf{and} $s.\text{arrival}$}
      \State \textbf{break} \Comment{Admit arrivals into spare rows}
    \EndIf
    \If{$bs \le N_{\max}/4$ \textbf{and} $s.\text{first\_blk\_done}$}
      \State \textbf{break} \Comment{Flush first output block under light load}
    \EndIf
  \EndIf
\EndFor
\State \textbf{Interval end:} \textsc{Scatter} surviving state, copy finalized blocks to host, return unused KV pages in $P_{\text{kv}}$
\end{algorithmic}
\end{algorithm}

\paragraph{Balancing throughput and latency.}
Ending an interval too early increases scheduling passes, while running too long wastes compute on retired rows, delays new arrivals, or holds back token streaming.
\systemname therefore ends an interval as soon as any of three conditions triggers:
\begin{itemize}\setlength{\itemsep}{0.5pt}\setlength{\parskip}{0pt}
  \item \textbf{Retired-row ratio cap.} The interval ends once $K = \lceil bs \cdot K_0 / 64 \rceil$ rows retire (with default $K_0 = 4$), once all rows retire, or if $P_{\text{kv}}$ runs empty. Scaling $K$ linearly with $bs$ caps retired-row padding at $6.25\%$ across batch sizes while amortizing scheduling passes across many steps.
  \item \textbf{Arrival and first-block responsiveness.} Under spare capacity ($bs < N_{\max}$), any new arrival ends the interval immediately so queued requests enter promptly. At low occupancy ($bs \le N_{\max}/4$), completing any request's first denoising block ends the interval immediately to flush initial output tokens and keep TTFT low. Both triggers deactivate automatically at saturation ($bs = N_{\max}$).
  \item \textbf{Maximum step bound $Q$.} Every interval runs at most $Q = 32$ steps, bounding streaming latency when few requests retire.
\end{itemize}

\paragraph{Lagged asynchronous status polling.}
Reading exit flags synchronously after every step would stall the GPU behind PCIe synchronization latency.
Instead, after each step $k$, the GPU enqueues a non-blocking copy of a three-integer status tuple into slot $k \bmod 4$ of a pinned host status ring.
This tuple carries the retired-row count, the first-block completion count, and the TP-reduced arrival flag.
Once $k \ge 2$, the host reads slot $(k - 2) \bmod 4$ with a two-step lag (Line~6 of Algorithm~\ref{alg:interval}).
Keeping two steps queued ahead hides host polling and kernel launch latency without blocking GPU execution.
Because block transitions and pool claims execute strictly in stream order on the GPU, the two-step lag introduces no races; at most two extra steps run after an exit trigger while retired or paused rows execute with empty KV prefixes.

\paragraph{Admission and memory reclamation.}
At interval start, the scheduler prioritizes resuming requests ahead of queued arrivals in FCFS order.
It admits new requests while free KV pages cover at least one $B$-token page per request.
If growing responses exhaust free KV pages, the scheduler reclaims committed KV pages from the most recently arrived active request.
Its compact unfinished block state remains intact in its GPU request slot, while committed pages are recomputed upon resumption.

\section{Implementation}
\label{sec:impl}
\label{sec:implementation}

\paragraph{GPU transition and state kernels.}
We implement \systemname on SGLang~\cite{sglang} and FlashInfer~\cite{flashinfer} in roughly 5,000 lines of Python and Triton.
It directly reuses SGLang's weight loading, tensor-parallel communication, and prefix-cache management aligned to $\texttt{page\_size} = B$.
Three fused Triton kernels handle in-place block transitions inside the captured $[bs, B]$ CUDA graph.
The first classifies rows and appends finalized blocks to a GPU output buffer.
The second claims pages from the KV page pool via a parallel prefix sum into SGLang's page table.
The third refreshes FlashInfer's page-index and \texttt{indptr} arrays in place on the GPU.

Two fused kernels, \textsc{Gather} and \textsc{Scatter}, copy unfinished block state between request slots and batch rows at interval boundaries.
A 4-slot pinned host-memory ring supports non-blocking lagged status polling.
Intra-step confidence and sampling updates run directly on TP-sharded logits rather than materializing full-vocabulary FP32 tensors.
Bulk KV page pool leasing hooks into SGLang's RadixCache eviction path so cached pages remain reclaimable under memory pressure.

\paragraph{Attention and decoder interface.}
Continuous multi-step intervals reuse FlashInfer's fixed query-shape non-split-KV paged attention inside the captured CUDA graph.
On models that normally append KV entries after self-attention, \systemname reorders the write before self-attention to support idle-row borrowing.
For long contexts, a block-causal Triton FlashAttention-2 kernel merges against FlashInfer paged prefix KV via \texttt{merge\_state}.
It uses isolated query offsets that leave captured CUDA-graph buffers intact while filling the exact same $B$-token KV pages.

To decouple the engine from specific diffusion rules, each decoder exposes five GPU methods (\texttt{gather}, \texttt{fresh}, \texttt{step}, \texttt{scatter}, and \texttt{reset\_rows}) over its own per-slot tensors.
This interface supports all four evaluated decoding rules (\emph{LowConfidence}, \emph{JointThreshold}, \emph{JointThresholdInDel}, and \emph{Renoise}).
It also supports separate-encoder models (DiffusionGemma), where \systemname pairs a causal-encode CUDA graph with a bidirectional-denoise CUDA graph and overlaps MoE communication.

\paragraph{Host-side post-processing fallback.}
Requests needing host-side post-processing (such as multi-token stop strings, log-probabilities, or grammar constraints) set a \texttt{host\_commit} flag.
They still run prompt transitions and idle-row borrowing on the GPU, but pause after each denoising block finishes and return to the host once completions reach $K$ or paused rows exceed 35\% of the batch.

\section{Evaluation}
\label{sec:evaluation}

We evaluate \systemname across six open block-diffusion models, multiple GPU counts, and both conversational and long-context workloads.
Our experiments measure peak throughput, online latency and capacity, mechanism ablations, scaling trends, long contexts with prefix caching, and decoding equivalence.

\subsection{Experimental Setup}
\label{sec:eval-setup}

\paragraph{Hardware and models.}
All experiments run on an 8$\times$NVIDIA A800-SXM4-80GB server interconnected via NVSwitch (CUDA 13.2).
Table~\ref{tab:models} lists our six open dense and MoE models, spanning 8B to 30B parameters, block sizes $B \in \{4, 32, 256\}$, and four decoding rules.
Unless noted otherwise, experiments use four-GPU tensor parallelism (TP4) and a maximum batch size of $N_{\max}=64$.
With $B \in \{4, 32, 256\}$, 64 rows span 256 to 16,384 active tokens per step.
All six models use a single default interval configuration ($K_0=4$, $Q=32$, $1.5\times$ EMA headroom).
Section~\ref{sec:eval-scale} extends the study to TP1--TP8 and $N_{\max}=4$--$256$.

\begin{table}[!htbp]
  \centering
  \caption{Evaluated block-diffusion models.}
  \label{tab:models}
  \scriptsize
  \renewcommand{\arraystretch}{0.92}
  \setlength{\tabcolsep}{4.2pt}
  \begin{tabular}{@{}llcll@{}}
    \toprule
    Model & Arch. & $B$ & Decoding rule & Prompt path \\
    \midrule
    SDAR-8B & Dense 8B & 4 & LowConf (0.9) & $B$-token block \\
    SDAR-30B & MoE 30B & 4 & LowConf (0.9) & $B$-token block \\
    LLaDA2.0-mini & MoE 16B & 32 & LowConf (0.95) & $B$-token block \\
    LLaDA2.1-mini & MoE 16B & 32 & JointThresh & $B$-token block \\
    LLaDA2.2-mini & MoE 16B & 32 & JointInDel & $B$-token block \\
    DiffusionGemma & MoE 26B & 256 & Renoise & Sep.\ encoder \\
    \bottomrule
  \end{tabular}
\end{table}

\paragraph{Workloads and metrics.}
Following prior LLM serving evaluations~\cite{vllm,sarathi}, our primary workloads are drawn from ShareGPT and Alpaca.
ShareGPT contains multi-turn conversations (median 105 / p90 627 prompt tokens; median 139 / p90 495 output tokens).
Alpaca contains single-turn instructions (median 14 / p90 31 prompt tokens; median 44 / p90 124 output tokens).

For \emph{peak throughput}, 1,024 closed-loop clients maintain continuous backpressure over a 120\,s steady-state window after 60\,s warmup (run-to-run drift $<1.8\%$), reporting output tokens per second.
For \emph{online serving}, requests arrive under a Poisson process on ShareGPT.
We report \emph{normalized end-to-end latency} (request end-to-end latency divided by output tokens, in ms/token)~\cite{orca,vllm}, mean and p99 TTFT, and \emph{time per output token} (TPOT).
An arrival rate is \emph{sustainable} when completions keep pace with at least 95\% of arrivals without unbounded queue growth~\cite{sarathi}, and \emph{serving capacity} is the highest sustainable rate.

\begin{figure*}[!t]
  \centering
  \includegraphics[width=1.0\textwidth]{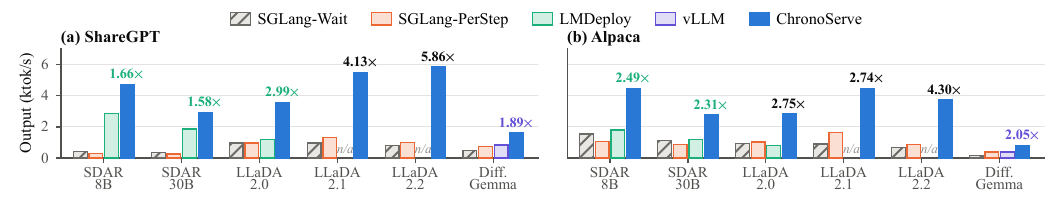}
  \caption{Peak closed-loop output throughput on ShareGPT and Alpaca (TP4, $N_{\max}=64$). Numbers above bars show speedup over the strongest baseline per model (green: LMDeploy, purple: vLLM, black: stronger SGLang); \textit{n/a} marks unsupported models.}
  \label{fig:throughput}
\end{figure*}

\paragraph{Baselines.}
Main benchmarks run with prefix caching disabled (evaluated in \S\ref{sec:eval-scale}) and with each baseline's unmodified decoding algorithm.
\begin{itemize}\setlength{\itemsep}{0.5pt}\setlength{\parskip}{0pt}
  \item \textbf{LMDeploy~\cite{lmdeploy}.} We run LMDeploy~0.11.1's block-diffusion backend from the FOCUS~\cite{focus} release (CUDA graphs on, approximate eviction off) on SDAR-8B, SDAR-30B, and LLaDA2.0-mini, with a one-line Triton RMSNorm KV-head stride fix for TP correctness.
  \item \textbf{vLLM~\cite{vllm}.} vLLM~0.31.0 natively supports DiffusionGemma. We run it with asynchronous scheduling (\texttt{--async-scheduling}) enabled under both 8K and 16K batched-token budgets and report the stronger result per metric.
  \item \textbf{Upstream SGLang~\cite{sglang}.} We evaluate both upstream modes across all six models: \emph{SGLang-Wait} (lock-batch waiting) and \emph{SGLang-PerStep} (per-step rescheduling; upstream SGLang's AR overlap scheduler does not support block diffusion). On DiffusionGemma, we apply matched LM-head chunking so batches reach 64 rows without OOM. Summaries compare against the stronger upstream mode per workload.
  \item \textbf{Controlled ablation variants.} We evaluate three incremental variants on the shared SGLang operator backend. \emph{Separate prompts} isolates prompt rounds with per-step scheduling. \emph{Co-batching (host)} applies \systemname's uniform $[bs, B]$ co-batching while keeping transitions and unfinished state on the host, isolating host-driven block scheduling~\cite{blockserve}. \emph{Co-batching + GPU state} adds the GPU state table while still rescheduling after every step.
\end{itemize}

\subsection{Peak Output Throughput}
\label{sec:eval-sat}

Across all six models and both datasets, \systemname consistently outperforms every production engine at TP4 (Figure~\ref{fig:throughput}).
Across the eight model--dataset configurations supported by LMDeploy and vLLM, \systemname achieves a 2.23$\times$ geometric-mean speedup.
Gains reach 2.99$\times$ on ShareGPT over LMDeploy on LLaDA2.0-mini (and 2.75$\times$ over the strongest baseline, 3.46$\times$ over LMDeploy, on Alpaca), and 1.89$\times$ and 2.05$\times$ over vLLM on DiffusionGemma.
Relative to the stronger upstream SGLang mode per workload, \systemname delivers a 3.76$\times$ geometric-mean speedup: 5.06$\times$ on ShareGPT and 2.79$\times$ on Alpaca, peaking at 10.95$\times$ on SDAR-8B ShareGPT where separate prompt rounds severely underfill batches.

Comparing TP1 and TP4 directly illustrates Equation~\eqref{eq:step-time}.
On a single GPU (TP1), where forward steps are longer and there is no cross-GPU coordination, \systemname achieves 1.06--1.61$\times$ higher peak throughput than LMDeploy across SDAR-8B and LLaDA2.0-mini (alongside 22--38\% lower normalized online latency and 20--79\% lower mean TTFT across sustainable rates).
At TP4, tensor parallelism shortens forward steps to 11--20\,ms, so LMDeploy's host scheduling and cross-process Ray coordination dominate.
On LLaDA2.0-mini ShareGPT, LMDeploy drops from 1,378\,tok/s at TP1 to 1,199\,tok/s at TP4, while \systemname scales to 3,587\,tok/s.
On DiffusionGemma ($B=256$), most responses finish within one denoising block.
\systemname outperforms vLLM and SGLang there through paired encode and denoise CUDA graphs, reused query-shape attention plans, and overlapped MoE communication.

\subsection{Online Serving Capacity and Latency}
\label{sec:eval-lat}

\begin{figure*}[!t]
  \centering
  \includegraphics[width=1.0\textwidth]{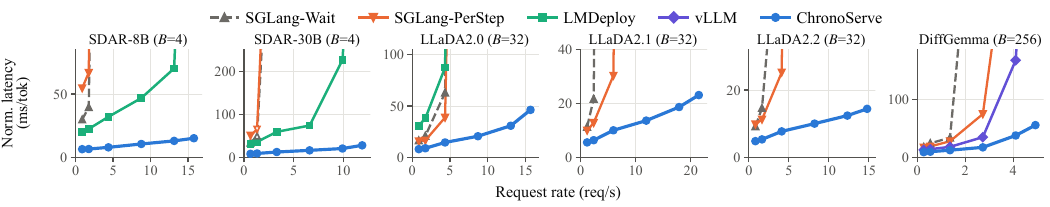}
  \caption{Normalized end-to-end latency vs.\ ShareGPT arrival rate (TP4). Filled and open markers denote sustainable ($\ge 95\%$ keep-up) and overloaded rates.}
  \label{fig:online}
\end{figure*}

\systemname substantially expands sustainable serving capacity while cutting normalized end-to-end latency across every model (Figure~\ref{fig:online} and Table~\ref{tab:online-summary}).
At TP4, it lowers normalized latency by 67--91\% relative to LMDeploy on SDAR-8B, SDAR-30B, and LLaDA2.0-mini, and raises serving capacity by up to 3.6$\times$ (15.66 vs.\ 4.35\,req/s on LLaDA2.0-mini).
On DiffusionGemma, \systemname cuts normalized latency by 26--78\% against vLLM and raises serving capacity by 20\%, from 4.11 to 4.93\,req/s.

\begin{table}[!htbp]
  \centering
  \caption{Online ShareGPT serving capacity (req/s) and latency reductions across sustainable arrival rates vs.\ LMDeploy ($^{\text{L}}$), vLLM ($^{\text{v}}$), or stronger upstream SGLang ($^{*}$).}
  \label{tab:online-summary}
  \scriptsize
  \renewcommand{\arraystretch}{0.92}
  \setlength{\tabcolsep}{2.4pt}
  \begin{tabular}{@{}lcccccc@{}}
    \toprule
    & \multicolumn{3}{c}{Capacity (req/s)} & \multicolumn{3}{c}{Latency red. (\%)} \\
    \cmidrule(lr){2-4} \cmidrule(l){5-7}
    Model & SGL & LM/vLLM & Ours & Norm. & TTFT & p99 \\
    \midrule
    SDAR-8B$^{\text{L}}$        & 1.75 & 13.16 & \textbf{15.79} & 67--82 & 80--90 & 78--94 \\
    SDAR-30B$^{\text{L}}$       & 0.66 &  9.92 & \textbf{11.90} & 73--91 & 83--95 & 76--96 \\
    LLaDA2.0-mini$^{\text{L}}$  & 4.35 &  4.35 & \textbf{15.66} & 74--83 & 76--85 & 75--84 \\
    LLaDA2.1-mini$^{*}$         & 5.96 & ---   & \textbf{21.46} & 45--67 & 46--65 & 50--72 \\
    LLaDA2.2-mini$^{*}$         & 4.11 & ---   & \textbf{14.79} & 48--69 & 49--69 & 59--77 \\
    DiffGemma$^{\text{v}}$      & 2.74 &  4.11 & \textbf{4.93}  & 26--78 & 19--76 & 10--74 \\
    \bottomrule
  \end{tabular}
\end{table}

Relative to stronger upstream SGLang, \systemname increases serving capacity by 1.8$\times$--18$\times$, reaching 9$\times$ on SDAR-8B and 18$\times$ on SDAR-30B where separate prompt rounds stall active generation.
Across all sustainable upstream load points, \systemname matches or beats both upstream SGLang modes on TPOT, while sustaining traffic well past the rates where upstream overloads.

\begin{figure*}[!t]
  \centering
  \includegraphics[width=1.0\textwidth]{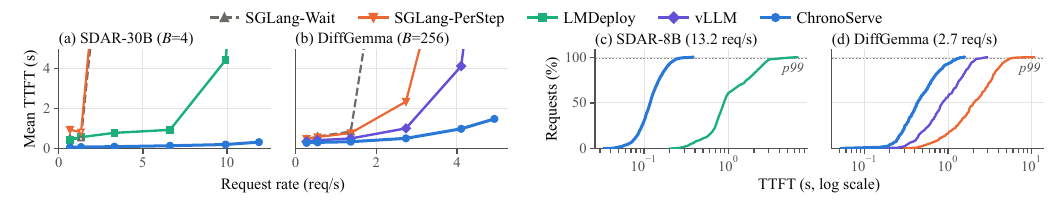}
  \caption{Time to first token (TTFT) on ShareGPT (TP4). Panels (a)--(b) show mean TTFT vs.\ arrival rate (filled markers: sustainable rates). Panels (c)--(d) show per-request TTFT CDFs at matched rates. Both SGLang modes overload in (c), and \emph{SGLang-Wait} overloads in (d).}
  \label{fig:tail}
\end{figure*}

\subsection{Time to First Token and Tail Latency}
\label{sec:eval-ttft}

\systemname sharpens both average and tail prompt responsiveness under conversational traffic (Figure~\ref{fig:tail}).
Across sustainable rates, it reduces mean TTFT by up to 95\% over LMDeploy (Figure~\ref{fig:tail}a) and up to 87\% over upstream SGLang.
On DiffusionGemma (Figure~\ref{fig:tail}b), mean TTFT drops by up to 76\% against vLLM, from 4.14\,s down to 0.99\,s at 4.1\,req/s.
Tail latency improves even more sharply.
On SDAR-8B at 13.2\,req/s (Figure~\ref{fig:tail}c), \systemname achieves a 0.27\,s p99 TTFT, more than 3$\times$ below LMDeploy's 0.88\,s median and 16$\times$ below its 4.42\,s p99.
On DiffusionGemma at 2.7\,req/s (Figure~\ref{fig:tail}d), p99 TTFT drops to 1.36\,s, versus 2.56\,s for vLLM and 5.80\,s for \emph{SGLang-PerStep}.
Across all sustainable rates against LMDeploy, \systemname also cuts p99 TPOT by over 70\% so token streaming stays smooth across multi-step intervals.

\subsection{Ablation Study and Overheads}
\label{sec:eval-ablation}
\label{sec:eval-borrow}
\label{sec:eval-design}
\label{sec:eval-micro}
\label{sec:eval-overhead}

\begin{figure}[!htbp]
  \centering
  \includegraphics[width=1.0\columnwidth]{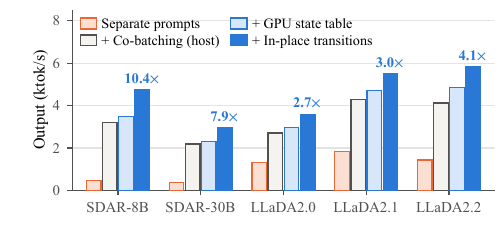}
  \caption{Cumulative ShareGPT output throughput across the five $B$-token prompt models (TP4, $N_{\max}=64$). Numbers above bars show total speedup over \emph{Separate prompts}.}
  \label{fig:ablation}
\end{figure}

\paragraph{Co-batching, GPU state table, and in-place transitions.}
Figure~\ref{fig:ablation} enables each \systemname mechanism incrementally on saturated ShareGPT across the five $B$-token prompt models.
Co-batching prompt and denoising blocks fills all 64 batch rows (up from 4.3--14.1 rows under separate prompt rounds) and raises throughput by 3.56$\times$ (geometric mean).
At the same time, mixing single-step prompt blocks with multi-step denoising blocks exposes the per-step transition bottleneck.
Table~\ref{tab:runtime-counters} shows that an average of 5 to 34 rows undergo a block transition on every step.

Moving unfinished block state and block transitions onto the GPU eliminates roughly 90\% of scheduling passes.
Intervals stretch to 8--15 steps and resolve up to 2,423 transitions/s on the GPU.
This yields a 1.37$\times$ geometric-mean (up to 1.50$\times$) net throughput speedup over \emph{Co-batching (host)}: the GPU state table contributes 9\%--18\%, and GPU in-place transitions add a further 20\%--36\%.
Accounting for retired-row padding and the two-step polling lag, 97.0\%--97.5\% of GPU row-steps perform useful compute across all models.
In single-GPU Nsight Systems traces of SDAR-8B, the median inter-step GPU idle gap shrinks from 5.89\,ms to 0.07\,ms, and active GPU busy time rises from 80.5\% to 97.3\%.

\begin{table}[!htbp]
  \centering
  \caption{Saturated ShareGPT execution counters and 65-slot state memory ($\le 1\%$ of KV pool). \emph{Sched./s}: \emph{Co-batching (host)} $\to$ \systemname. $^*$Separate encoder ($B=256$).}
  \label{tab:runtime-counters}
  \scriptsize
  \renewcommand{\arraystretch}{0.92}
  \setlength{\tabcolsep}{3.0pt}
  \begin{tabular}{@{}lcccc@{}}
    \toprule
    Model & Steps/intv. & Sched./s & Trans./s & State mem. \\
    \midrule
    SDAR-8B         & 14.2 & 59.2 $\to$ 5.9 & 2,423 & 4.0\,KiB \\
    SDAR-30B        & 14.5 & 39.1 $\to$ 3.4 & 1,461 & 4.0\,KiB \\
    LLaDA2.0-mini   & 12.7 & 38.9 $\to$ 3.9 &   225 & 20.0\,KiB \\
    LLaDA2.1-mini   &  8.4 & 38.7 $\to$ 5.7 &   355 & 20.0\,KiB \\
    LLaDA2.2-mini   &  8.4 & 24.1 $\to$ 3.4 &   213 & 1.66\,MiB \\
    DiffusionGemma$^*$ & 2.0 & 2.0 $\to$ 1.0 &   3 & 89.6\,MiB \\
    \bottomrule
  \end{tabular}
\end{table}

\begin{figure}[!htbp]
  \centering
  \includegraphics[width=1.0\columnwidth]{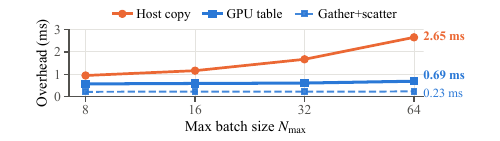}
  \caption{Interval start-and-end rescheduling latency vs.\ maximum batch size $N_{\max}$ on LLaDA2.1-mini.}
  \label{fig:overhead}
\end{figure}

\paragraph{State-table and memory overheads.}
Discarding unfinished intra-block state across intervals forces repeated block restarts and wastes over 80\% of GPU steps.
Figure~\ref{fig:overhead} measures total interval start-and-end latency on LLaDA2.1-mini as $N_{\max}$ grows from 8 to 64.
Copying state through host memory grows linearly with batch size to 2.65\,ms at $N_{\max}=64$.
\systemname's GPU state table holds total rescheduling latency flat below 0.7\,ms across all batch sizes, reducing state-transfer latency by 9.5$\times$ at $N_{\max}=64$.
Pre-allocating 65 request slots uses at most 1\% of the KV cache pool, from 4.0\,KiB on SDAR to 89.6\,MiB on DiffusionGemma.
Transient unclaimed pages in the leased KV page pool average only 0.17\% of total KV capacity (0.07\%--0.24\% across pool settings).

\paragraph{Host-side post-processing overhead.}
For workloads requiring host-side post-processing (\S\ref{sec:impl}), \systemname sustains 4,106--4,124\,tok/s (1.32--1.33$\times$ over \emph{Co-batching (host)}) on SDAR-8B when 25\% of requests set \texttt{host\_commit}, and 3,451\,tok/s (1.15$\times$) when all requests require host commits.

\begin{figure}[!htbp]
  \centering
  \includegraphics[width=1.0\columnwidth]{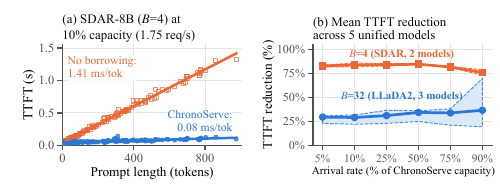}
  \caption{Idle-row borrowing on ShareGPT (TP4): (a) per-request TTFT vs.\ prompt length at 10\% capacity; (b) median and min--max mean TTFT reduction across the five $B$-token prompt models.}
  \label{fig:borrowing}
\end{figure}

\paragraph{Idle-row borrowing.}
Idle-row borrowing eliminates the linear TTFT growth of single-block prompt ingestion under non-saturated load (Figure~\ref{fig:borrowing}).
On SDAR-8B at 10\% capacity (Figure~\ref{fig:borrowing}a), disabling borrowing ingests one 4-token prompt block per step, so TTFT climbs linearly at 1.41\,ms/token (325\,ms mean).
Enabling borrowing flattens this slope to 0.08\,ms/token and cuts mean TTFT by 82\% to 58\,ms.
Across the five models (Figure~\ref{fig:borrowing}b), borrowing reduces light-load mean TTFT by 82--86\% on $B=4$ SDAR models and retains 73--79\% savings at 90\% capacity.
On $B=32$ LLaDA2 models, light-load TTFT drops by 22--32\% because prompts span 8$\times$ fewer blocks.

\paragraph{Interval control and adaptive KV page pool.}
Responsive exit triggers and EMA pool sizing keep tail latency tight with negligible throughput loss on ShareGPT.
On DiffusionGemma, disabling spare-capacity arrival exits and low-occupancy first-block flushes raises mean TTFT by 30\% at light load and 79\% near saturation.
On saturated SDAR-8B, sweeping $K_0 \in \{1, 2, 4, 8, 16\}$ peaks at $K_0=4$ (4,805\,tok/s).
Tightening the streaming cap 4$\times$ from $Q=32$ to $Q=8$ keeps worst-case flush delay under 100\,ms at only 2.1\% throughput cost (4,702 vs.\ 4,805\,tok/s).
Across online Poisson arrivals from 10\% to 90\% capacity, EMA pool sizing cuts pool exhaustions by 72.1\% (1,793 to 501) compared with single-interval tracking and lowers p99 TPOT by 8.1\%--9.2\% at 50\%--90\% load.

\subsection{Scalability, Long Contexts, and Prefix Caching}
\label{sec:eval-scale}

\begin{figure}[!htbp]
  \centering
  \includegraphics[width=1.0\columnwidth]{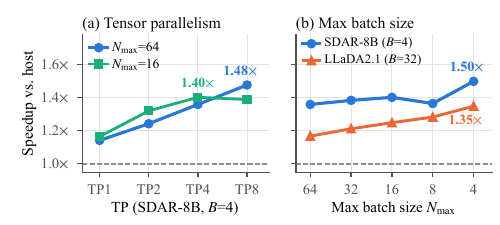}
  \caption{In-place GPU transition speedup over \emph{Co-batching + GPU state} on saturated ShareGPT.}
  \label{fig:mechanism}
\end{figure}

\paragraph{Scaling across parallelism and batch size.}
Equation~\eqref{eq:step-time} ($T_{\text{step}} = T_{\text{fwd}} + T_{\text{sched}}$) predicts how in-place GPU transitions scale.
Any change that shortens $T_{\text{fwd}}$ amplifies the gain from eliminating $T_{\text{sched}}$, while long forward steps naturally reduce $T_{\text{sched}}$'s share.
Figure~\ref{fig:mechanism} confirms this trend across tensor parallelism and batch sizes.
Scaling SDAR-8B from TP1 to TP8 at $N_{\max}=64$ (Figure~\ref{fig:mechanism}a) cuts forward step time from 25.7\,ms to 11.2\,ms.
Transition speedup climbs monotonically from 1.14$\times$ to 1.48$\times$ over \emph{Co-batching + GPU state}.
At $N_{\max}=16$, speedup reaches 1.40$\times$ at TP4 before TP8 all-reduce latency bounds 16-row steps.

Lowering $N_{\max}$ from 64 to 4 similarly shortens forward steps (Figure~\ref{fig:mechanism}b).
In-place transitions then raise throughput by 1.50$\times$ on SDAR-8B and 1.35$\times$ on LLaDA2.1-mini over \emph{Co-batching + GPU state}, reaching 1.81$\times$ and $>2.6\times$ over LMDeploy.
Scaling $N_{\max}$ up to 128 and 256 lifts SDAR-8B throughput smoothly from 4,805 to 5,196 and 6,108\,tok/s.
This maintains 1.39--1.41$\times$ gains over \emph{Co-batching (host)} and 1.24--1.38$\times$ over LMDeploy at $\ge 97.0\%$ useful row-steps.
LLaDA2.1-mini reaches 6,591\,tok/s at $N_{\max}=128$ (4,096 active tokens/step), or 1.26$\times$ over \emph{Co-batching (host)}.

\begin{figure}[!htbp]
  \centering
  \includegraphics[width=1.0\columnwidth]{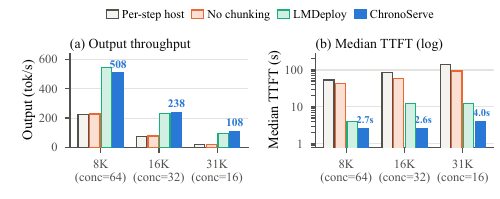}
  \caption{Long-context saturated throughput and median TTFT on SDAR-8B ($B=4$, TP4) across 8K, 16K, and 31K prompts.}
  \label{fig:longctx}
\end{figure}

\paragraph{Long contexts.}
Figure~\ref{fig:longctx} evaluates SDAR-8B ($B=4$, TP4) on 8K, 16K, and 31K prompts (up to 7,928 blocks per request).
Compared with non-chunked borrowing, block-aligned chunked prefill lifts saturated output throughput by 2.23$\times$, 3.02$\times$, and 5.64$\times$ (to 508, 238, and 108\,tok/s).
It also cuts median TTFT by 16--24$\times$, from 43.5, 57.9, and 94.2\,s down to 2.67, 2.56, and 3.99\,s.
Against LMDeploy, \systemname trades 6\% throughput (0.94$\times$) for 1.50$\times$ lower median TTFT at 8K, and outperforms LMDeploy on both throughput (1.03$\times$ and 1.13$\times$) and median TTFT (4.74$\times$ and 3.05$\times$ lower) at 16K and 31K.

\paragraph{Shared prefix caching.}
On a 4K shared-prefix workload (16 shared prefixes, concurrency 64) on SDAR-8B, integrating KV page pool leasing with RadixCache eviction reaches 2,747\,tok/s and 0.27\,s median TTFT.
This yields 4.97$\times$ higher throughput and 45.8$\times$ lower TTFT than without prefix caching (553\,tok/s, 12.41\,s), and $+17.6\%$ higher throughput than unintegrated prefix caching.

\subsection{Decoding Equivalence}
\label{sec:eval-equiv}

\systemname changes how batches execute and how block transitions run without modifying attention masks, token probabilities, or convergence rules.
First, deterministic single-request and fixed-batch unit tests confirm \emph{bit-identical} token outputs and intermediate decoder state across arbitrary interval boundaries and physical row permutations.
Second, under dynamic concurrent serving, batch composition alters floating-point reduction order inside BF16 matrix multiplications.
Across all six models on GSM8K and HumanEval against upstream SGLang and vLLM (12 benchmark pairs), accuracy differences range from $-1.8$ to $+2.4$ percentage points, and all 95\% paired bootstrap confidence intervals contain zero.

\section{Related Work}
\label{sec:related-work}

\paragraph{Autoregressive LLM serving and asynchronous scheduling.}
Orca~\cite{orca}, vLLM~\cite{vllm}, SGLang~\cite{sglang}, and DeepSpeed-FastGen~\cite{fastgen} establish iteration-level continuous batching with paged KV caches.
Later systems refine prefill--decode sharing and scheduling.
Sarathi-Serve~\cite{sarathi} mixes chunked prefills with decodes in ragged batches to eliminate generation stalls, giving up fixed-shape decode CUDA graphs.
In block diffusion, prompt blocks and denoising blocks share a uniform $[1, B]$ shape, letting \systemname run both inside one captured CUDA graph (\S\ref{sec:cobatch}).
Other AR systems disaggregate prefill and decode~\cite{distserve,splitwise}, improve preemption, fairness, or migration~\cite{fastserve,vtc,llumnix}, or overlap intra-step execution~\cite{nanoflow}.

AR asynchronous and multi-step schedulers, such as vLLM~V1~\cite{vllmv1} and SGLang's overlap scheduler, hide CPU scheduling behind GPU execution.
They rely on the AR invariant that every row deterministically emits one token per step.
This lets the CPU predict next-step KV allocation and sequence lengths before the GPU finishes, and assumes emitted tokens capture full request state.
Speculative decoding~\cite{specdec,eagle} advances requests by variable token counts, but drafts and verifies in lockstep and commits accepted tokens every step.
Block diffusion breaks both assumptions: multiple rows cross block boundaries asynchronously based on the current step's GPU outputs, and interrupted rows hold unfinished intra-block state.
\systemname therefore moves block transitions onto the GPU first so the host scheduler can monitor multi-step intervals asynchronously via lagged polling.

\paragraph{GPU-resident execution.}
Compiler runtimes such as MPK~\cite{mpk} fuse operators \emph{within} a single forward pass into a persistent megakernel to cut kernel-launch overhead at small batch sizes.
\systemname addresses an orthogonal control-plane bottleneck \emph{across} consecutive steps and block transitions while keeping standard captured CUDA graphs and FlashInfer~\cite{flashinfer} paged attention.

\paragraph{Diffusion LLM acceleration and serving.}
Algorithmic dLLM accelerations include block-diffusion architectures~\cite{blockdiffusion,llada2,sdar,diffusiongemma}, adaptive parallel unmasking~\cite{fastdllm,fastdllmv2}, and feature or KV caching~\cite{dkvcache,dllmcache}.
These techniques are orthogonal to \systemname, and adaptive early stopping widens intra-batch step-count variance further.

Among dLLM serving frameworks, dInfer~\cite{dinfer} runs static whole-request micro-batches without row compaction, and OLED-MoE~\cite{oledmoe} focuses on static MoE expert offloading.
dLLM-Serve~\cite{dllmserve} targets full-sequence dLLMs by budgeting activation memory across cache-refresh and reuse phases.
LMDeploy~\cite{lmdeploy} serves block-diffusion models via separate host-scheduled prefill and denoising rounds.
Built atop LMDeploy, FOCUS~\cite{focus} adds approximate early-layer token eviction with per-step host state, which is orthogonal to \systemname's exact engine.
The concurrent preprint BlockServe~\cite{blockserve} introduces CPU-managed block-grained continuous batching for dual-cache dLLMs.
\systemname instead unifies prompt and denoising blocks in one CUDA graph, runs block transitions in place on the GPU, and invokes the host only on request lifecycle events.

\section{Conclusion}
\label{sec:conclusion}

Block-diffusion models organize generation into blocks of variable-step iterations, so block transitions occur an order of magnitude more often than request arrivals and completions.
\systemname takes block transitions out of batch scheduling.
The host scheduler intervenes only on request arrivals and completions, while the GPU executes multi-step intervals via prompt--denoising co-batching, in-place block transitions over pre-leased KV pages, and cross-interval state persistence.
Across six open block-diffusion models, \systemname delivers 2.23$\times$ higher multi-GPU peak throughput on average than LMDeploy and vLLM.
Under online traffic, it expands serving capacity by up to 3.6$\times$ with substantially lower latency.

\bibliographystyle{plain}
\bibliography{references}
\end{document}